\documentclass[%
 reprint,
 twocolumn,
 amsmath,amssymb,
 aps,
 prl,
 nofootinbib,
 tightenlines,
 nobibnotes,
 longbibliography
]{revtex4-2}

\usepackage{graphicx}
\usepackage{dcolumn}
\usepackage{bm}
\usepackage{hyperref}

\usepackage{color}
\usepackage{mathrsfs}
\usepackage{amsmath}
\usepackage{stfloats}
\usepackage{float}
\usepackage{gensymb}
\usepackage{braket}

\definecolor{Green}{RGB}{0,100,0}
\definecolor{Blue}{RGB}{51,153,255}
\definecolor{Red}{RGB}{151,010,010}

\usepackage{capt-of}

\begin{document}

\title{
Heralded Spontaneous Raman Spectroscopy
}

\author{Andrew A. Voitiv}
\email[]{andrew.voitiv@lkb.ens.fr}%
\author{Hilton B. de Aguiar}
\email[]{h.aguiar@lkb.ens.fr}%
\affiliation{Laboratoire Kastler Brossel, ENS-Universit\'{e} PSL, CNRS, Sorbonne Universit\'{e}, Coll\`{e}ge de France, 24, rue Lhomond, 75005 Paris, France
}%

\date{\today}

\begin{abstract}
Spontaneous Raman spectroscopy is a label-free and minimally-invasive modality of optical microscopy for the molecular fingerprinting and chemical analysis of materials. The strengths of spontaneous Raman are in its experimental simplicity and material non-intrusiveness, which also comes with weaknesses in low signal levels and susceptibility to parasitic background sources. Typically, coherent Raman effects and techniques are employed to overcome this signal limitation but at the cost of experimental complexity and, often, loss of chemical quantitation---the quantitative determination of relative chemical concentrations. In this work, we show how the intrinsic quantum correlations in spontaneous Raman scattering can be exploited to enhance the chemical and quantitative capabilities of Raman spectroscopy, using commercial single-photon detectors and common structured-light technologies. By heralding spectrally-resolved Stokes photons with their correlated antiStokes photons, originating from shared quanta of molecular vibrations under a single-beam laser excitation, we demonstrate chemical-specific and noise-suppressed spontaneous Raman spectroscopy. Our results establish these spontaneous Raman correlations as a promising resource for applications in robust chemical imaging and microspectroscopy.
\end{abstract}

\maketitle

\section*{Introduction}

Spontaneous Raman scattering has been an invaluable tool in optical microscopy~\cite{Mertz2010, Opilik2013}, with applications spanning biological imaging of cell and tissue structures~\cite{Cheng2015}, interrogating electrochemical and battery-material charging mechanisms~\cite{Flores2018, Pandya2024}, and even \textit{in situ} extraterrestrial exploration~\cite{Lopez-Reyes2025}. The key to the widespread accessibility and usefulness of Raman-scattered light in diagnostic analysis is that it requires no invasive external labeling and provides so-called \textit{fingerprints}---unique signatures---of the distinct vibrational modes constituting a chemical species. In particular for its democratized application across myriad fields, spontaneous Raman spectroscopy requires only a single excitation field (pulsed or continuous wave) and comes with minimal experimental complexity, offering a simple and broadly accessible platform.

\begin{figure}[!h]
\centering
\includegraphics[width=\linewidth]{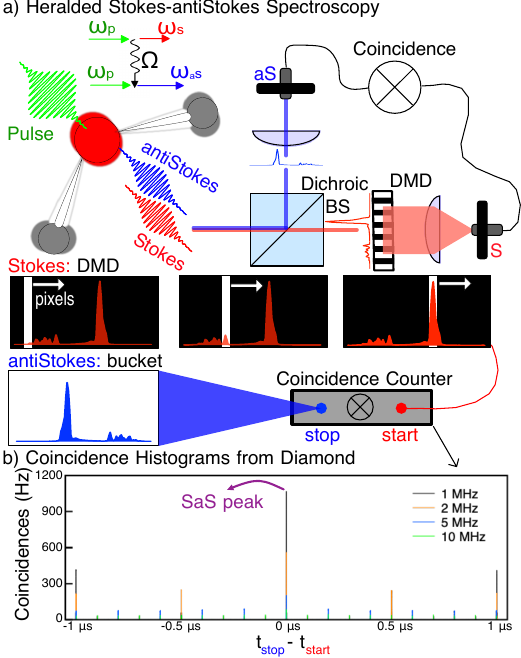}
\caption{(a) The concept of heralded SaS spectroscopy, including bucket detection of antiStokes (aS) photons and raster scanning Stokes (S) photons with a digital micromirror device (DMD). (b) Characteristic histograms of SaS coincidences, measured on diamond which has single Raman mode, measured for different repetition rates each with an average power of 30 mW. The central peak is dominate---corresponding to the four-wave SaS Feynman diagram picture. Only the central peak is selected for SaS spectra.}
\label{fig:concept}
\end{figure}

The practical utility of spontaneous Raman is, however, often limited by the inherently weak Raman scattering cross section, leading to extremely low signal levels compared to other modalities such as fluorescence or multiphoton microscopy~\cite{Luu2024}. This leads to reduced sensitivity in the presence of strong, competing background sources such as parasitic fluorescence and elastic (Rayleigh) scattering. This central challenge of low signal ceiling and high noise floor poses limitations on certain applications requiring high contrast with low photon flux, e.g., \textit{in vivo} biological imaging or tracking the dynamics of sensitive catalysts and batteries~\cite{Pandya2024}.

In the past several decades, approaches in the coherent scattering of light have been developed to overcome the limitations of spontaneous Raman~\cite{Cheng2013}. Most prominently, these include coherent antiStokes Raman scattering (CARS)~\cite{Maker1965} and stimulated Raman scattering (SRS)~\cite{Eckhardt1962}, which boost signal levels via nonlinear optical interactions. However, the success of these techniques relies on more complex experimental construction compared to spontaneous Raman, requiring multiple phase-coherent and time-synchronized excitation fields. Even more disadvantageously, the coherent effects---such as phase- (and time-) dependent interference between modes---of these approaches destabilize the ability for chemical \textit{quantitation}~\cite{Manifold2022}, which is the ability to quantify different chemical species under the pump-probe. If the Raman signals of the species superpose coherently, rather than incoherently as in spontaneous Raman, then applications such as chemical imaging are limited~\cite{Zhao2025}.

Conversely, within the regime of spontaneous Raman, advancements in computational tools on the detection end have allowed speed-ups in chemical and biological Raman imaging~\cite{Davis2011,Wilcox2012,Soldevila2019,Sturm2019,Gentner2024}. These techniques combine ultrafast single-photon detectors---usually used in quantum optics experiments---with advancements in numerical reconstruction, to avoid the excessively large volumes of data and slow acquisition times of spontaneous Raman imaging. While compressive spontaneous Raman can perform the chemical quantitation needed to speed up Raman imaging~\cite{Wilcox2012,Refregier2018}, these detection-based schemes are susceptible to potentially long integration times upon the presence of inundating levels of background light. Thus, there remains strong motivation to improve the performance of spontaneous Raman spectroscopy in a way that preserves its experimental simplicity while enhancing its contrast and sensitivity.

A quantum effect in the \textit{spontaneous} Raman scattering phenomena could be exploited for enhanced spectroscopy and imaging. In the Raman process, an incident photon from a probing laser beam is inelastically scattered, either redshifted (Stokes) or blueshifted (antiStokes). These two scattering events are often assumed to come from different uncorrelated events. However, Klyshko recognized in 1977 that the emission of a Stokes photon creates a vibrational excitation that can subsequently be annihilated through emission of an antiStokes photon, leading to correlations between the two \textit{fields} mediated by a shared phonon excitation~\cite{Klyshko1977}. These correlated events are coined Stokes--antiStokes (SaS) pairs and they have been experimentally measured~\cite{Lee2012}, explored as a platform for quantum memories and quantum information~\cite{Lee2012,Vento2023}, and proposed as an accessible/economical source~\cite{Kasperczyk2016} of entangled photons for polarization-basis qubits~\cite{Velez2020}. 

Despite these rapidly growing developments, it has remained an unexplored open question whether the intrinsic SaS correlations present in spontaneous Raman scattering can be leveraged to perform robust spectroscopy and imaging for two primary reasons. The first obstacle is that the coincidence counts from SaS emission, typically on the order of 10 Hz or less~\cite{Kasperczyk2015, Kasperczyk2016}, are prohibitively low for applications. The second problem is due to the coherent nature of SaS correlations in the field of the scattered light~\cite{Klyshko1977}. Under femtosecond pulse excitation, the SaS spectrum can have a dispersive lineshape characteristic of $\chi^{(3)}$ nonlinearities~\cite{Vento2025}. Thus, one may expect the same coherent artifact issues, arising from interference with the non-resonant background, that have plagued CARS quantification for decades~\cite{Zhao2025}. This poses a fundamental challenge of accessing the field in the SaS correlations for chemical quantitation, stalling an otherwise promising candidate for enhanced quantum-based chemical sensing and imaging.

Here, we propose and demonstrate novel capabilities of SaS spontaneous Raman spectroscopy, using correlated antiStokes photons to herald coincidences with spectrally resolved Stokes photons, as illustrated in Fig.~\ref{fig:concept}~(a). The key result is that we retrieve a spontaneous Raman SaS spectrum with the same chemical information as its classical counterpart, enabling accurate chemical quantitation. In addition, the heralded SaS correlations have significantly improved contrast against background signals. Experimentally, we address the signal yield in SaS correlations by improving its emission rate 100-fold over previous works, hence pushing SaS spectroscopy towards imaging-ready applications. We illustrate the advantage of the technique through measurements on several samples and with background-resilient demonstrations.

\section*{Model and Simulation}

We begin with a simple model synthesized from previous works~\cite{Schlawin2026, Klyshko1977, Parra-Murillo2016}. As depicted with the Feynman diagram in Fig.~\ref{fig:concept}, a pump photon excites the molecular vibration, scattering a Stokes photon. Within the same laser pulse, and within the vibrational lifetime of the molecule ($\lesssim 10 $ ps), a second pump photon scatters an antiStokes photon. We restrict our attention in this work to the case where a dichroic beamsplitter separates the Stokes (S) and antiStokes (aS) frequencies ($\omega$). Using bra-ket notation to represent the different frequency states, we define a basis of $\{ \ket{\omega_{\mathrm{S}}} \}$ for the Stokes photons and a basis of $\{ \ket{\omega_{\mathrm{aS}}} \}$ for the antiStokes photons. We then write the total two-photon state as
\begin{equation} \label{SaS}
    \ket{\Psi_{\mathrm{SaS}}} = \int \int \mathrm{d} \omega_{\mathrm{S}} \, \mathrm{d} \omega_{\mathrm{aS}} \, \Phi_{\mathrm{SaS}} \ket{\omega_{\mathrm{S}}, \omega_{\mathrm{aS}}},
\end{equation}
where the joint spectral amplitudes $\Phi_{\mathrm{SaS}}$ are the time-dependent ($t$) complex coefficients for each scattered frequency pair, represented by the two-photon ket $\ket{\omega_{\mathrm{S}}, \omega_{\mathrm{aS}}}$. Here, the time dependence is a convolution of the excitation pulse duration and the Raman lifetime of the phonon generating the pair, each defined momentarily. In sum, this joint spectral amplitude $\Phi_{\mathrm{SaS}}$ is what describes the two-photon SaS frequency state and its temporal evolution. 

The SaS state that is generated follows phase-matching and energy conservation conditions relative to the pump field~\cite{Klyshko1977}. Here, we assume the pump field is monochrome, represented by $\ket{\omega_p}$, with a finite temporal Gaussian pulse width of $\sigma_p$. Additionally, we consider the scattered Stokes and antiStokes in a collinear geometry with the pump photons. In this simple model, we ignore the spatial modes of the four fields and we consider only the interaction point in the sample at the focus of the excitation laser, $z=0$. Because we are concerned with SaS correlations on the timescale of the Raman lifetimes, detector latencies, and pump temporal envelope, respectively, the fast oscillatory term of the excitation pulses, $e ^{-i \, \omega_p t}$, is not relevant and we work in a rotating frame with the pump.

The SaS state, Eqn. \ref{SaS}, is measured with detectors, yielding coincidence counts of frequency pairs which can be visualized in what are commonly referred to as correlation maps~\cite{Schmidt2021}. The projective state measurements of our system are performed with devices that can discretely measure frequencies with a given timing resolution. Assuming equivalent devices in each path, S and aS, of the two-arm setup, we write these devices as
\begin{equation} \label{devices}
\begin{split}
    \ket{\Lambda_\mathrm{S}} = h_d(t) \ket{\omega_{\mathrm{S}}} \, &, \ket{\Lambda_{\mathrm{aS}}} = h_d(t) \ket{\omega_{\mathrm{aS}}}, \\
    \ket{\Lambda} =& \ket{\Lambda_{\mathrm{S}}, \Lambda_{\mathrm{aS}}},
\end{split}
\end{equation}
where $h_d(t)$ is the instrument response function (IRF) of each detector. For single-photon avalanche diode (SPAD) detectors, which we employ in the experiment, each $h_d(t)$ is the convolution of a Gaussian envelope and an exponential decay---the former representing the jitter, or detector latency, and the latter the diffusion tail of the photo-generated carriers~\cite{Becker2005}.

\begin{figure}[!h]
\centering
\includegraphics[width=\linewidth]{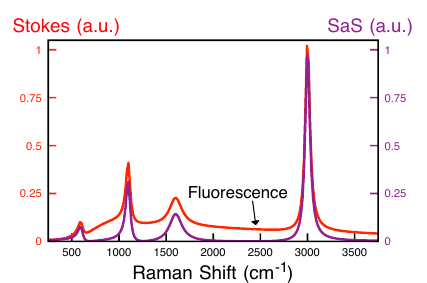}
\caption{In red, simulated spontaneous Raman spectrum (continuous-wave excitation), consisting of four Raman modes and a small fluorescent background. In purple, the corresponding SaS spectrum computed from the coincidence projection measurement of each Stokes frequency with the bucketed antiStokes signals, with a coincidence window of 25 ps. Larger coincidence windows incorporate larger amounts of fluorescent signal, which degrades the background resilience. Chiefly, the heralded SaS spectrum accurately retrieves the chemical specificity of the classical Raman spectrum.}
\label{fig:simulation}
\end{figure}

With the joint state of Eqn.~\ref{devices}, the experimental coefficients of each Stokes--antiStokes frequency pair can thus be measured,
\begin{equation} \label{coeffs}
    |c_{\mathrm{SaS}}|^2 = |\braket{\Lambda|\Psi_{\mathrm{SaS}}}|^2.
\end{equation}
In the the experimental results forthcoming, we perform \textit{bucket} detection of the antiStokes frequencies in the coincidence measurements, as depicted in Fig.~\ref{fig:concept}~(a). This can be expressed as
\begin{equation} \label{spec_SaS}
    \mathrm{I_{\mathrm{SaS}}} = \int \mathrm{d} \omega_{\mathrm{aS}} \, |c_{\mathrm{SaS}}|^2,
\end{equation}
where $\mathrm{I_{\mathrm{SaS}}}$ is the heralded SaS spectrum mapped over the Stokes frequencies. In the same sense, the classical Stokes spectrum that is measured is written as single-photon, single-detector intensity measurement:
\begin{equation} \label{spec_S}
    \mathrm{I_{\mathrm{S}}} = |\braket{\Lambda_{\mathrm{S}} |\psi_{\mathrm{S}}}|^2,
\end{equation}
where $\ket{\psi_\mathrm{S}} = \int \mathrm{d} \omega_{\mathrm{S}} \, c_\mathrm{S} \ket{\omega_{\mathrm{S}}}$ is the Stokes state.

We can simulate correlation maps of frequency pairs of $\omega_{\mathrm{S}}$ and $\omega_{\mathrm{aS}}$ with Eqn.~\ref{coeffs} by phenomenologically modeling a Raman spectrum as a superposition of damped, driven harmonic oscillators~\cite{Schlawin2026}. In the example shown in Fig.~\ref{fig:simulation}, we build a Raman spectrum consisting of four different modes. We also incoherently superpose a low-level fluorescent background with a broad spectral width and a slowly decaying lifetime, $\tau_F = 1$ ns. In contrast, each of the four Raman modes are assigned lifetimes of $\tau_R = 4$ ps, an arbitrary approximation for organic molecules. The excitation pulses are modeled with $\sigma_p = 50$ ps, to simulate the experimental laser. Lastly, the detector IRFs, $h_d (t)$, are constructed with a jitter of 35 ps and diffusion tail decay constant of 200 ps, which reflect the parameters used in our experimental measurements. 

Crucially for chemical quantitation, this model reveals that SaS spectroscopy preserves Raman chemical specificity while providing contrast improvement over noise. In red of Fig.~\ref{fig:simulation} is the classical spontaneous Raman spectrum, Eqn.~\ref{spec_S}. In purple is the result of coincidence measurements of the Stokes photons---for each spectral frequency---with the bucketed antiStokes photons, Eqn.~\ref{spec_SaS}. By taking a coincidence window of 25 ps, remarkably, the resulting spectrum demonstrates background suppression of the fluorescence relative to the classical spectrum. Using a smaller coincidence window could further suppress the background counts but at the cost of lowering the SaS signal itself; on the other hand, larger and larger windows introduce more of the fluorescent signal and degrade---or indeed potentially null---the enhancement. Most importantly, and a key result for chemical quantitation, is that the coincidence measurement preserves the spectral signatures of the underlying Raman response, recovering the four Raman modes present in the model. There are no parasitic, coherent superposition effects in heralded SaS spectroscopy between the Raman modes, as opposed to those seen in coherent Raman spectroscopy~\cite{Cheng2004,Wurpel2006,Valensise2020}. Thus, the antiStokes-heralded SaS measurement retains chemical quantitation, making it amenable to existing spontaneous Raman spectroscopy techniques including multiplexed compressive sensing and chemical-quantifying Raman imaging.

\section*{Experiment and Results}

We move next to the experimental demonstration. The first obstacle to applying SaS to optical microscopy is the low count rate of the correlated pairs. As depicted in Fig.~\ref{fig:concept}, the SaS process is a four-photon interaction mediated by a phonon and two pump photons arriving within the coherent vibrational lifetime. Due to the low cross-sectional probability of spontaneous Raman, this requires a high pulse energy to generate the correlated pair. With traditional femtosecond laser pulses in the pJ scales of energy, typical SaS count rates can be as high as 10~Hz for a strong SaS source such as diamond pumped at 100~mW~\cite{Kasperczyk2015}, and even lower for organic liquids such as water~\cite{Kasperczyk2016}, requiring large integration times.

\begin{figure}[!h]
\centering
\includegraphics[width=\linewidth]{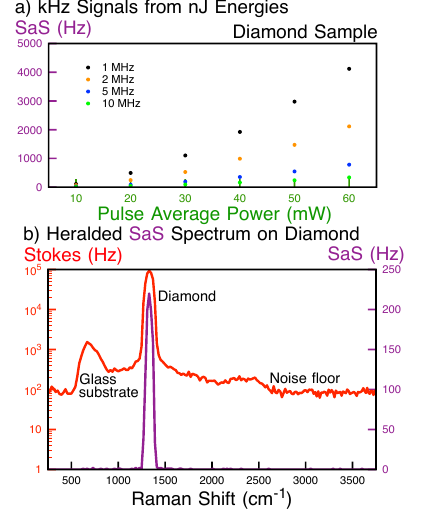}
\caption{(a) SaS signals for increasing excitation pulse energies, for different repetition rates (legend) for increasing average powers ($x$-axis). At slower repetition rates, the peak energies are higher, resulting in stronger quadratically-scaling SaS signals.  (b) The spectrally-resolved Stokes and antiStokes-heralded SaS spectrum, measured simultaneously, for the same diamond material taken at 30 mW average power and 1 MHz repetition rate. Each DMD pixel has a spectral resolution of approximately $20 \, \mathrm{cm}^{-1} $, and the exposure time at each pixel is 1 s.}
\label{fig:characterization}
\end{figure}

To unlock the practicality of SaS coincidences for spontaneous Raman spectrometry, we employ a laser with three key features. (See the Supplementary Information for a detailed list of the experimental components.) \emph{First}, the 50~ps pulse width and relatively narrow spectral bandwidth allows for high-resolution classical spectral measurements alongside high-resolution SaS coincidence counts. This is in contrast with previous SaS works where the high-resolution spectrum is measured with a CW laser source separate from the femtosecond source generating the photon pairs. High-resolution spectroscopy is important to increase the accuracy in chemical quantitation upon de-mixing multiple species. \emph{Second}, by tuning the repetition rate of this laser from 10~MHz down to 1~MHz, we readily reach tens of nJ of peak energy at modest average powers of tens of mW. Such relatively high peak energies significantly improve the SaS probabilities, unlocking kHz counting rates for SaS signals, as seen in Fig.~\ref{fig:characterization}~(a). These measurements were made on diamond, selecting in the Stokes-arm spectrometer the Raman peak seen in Fig.~\ref{fig:characterization}~(b). A quadratic scaling of the SaS counts with laser power, as predicted with the Feynman diagram of Fig.~\ref{fig:concept}, is confirmed~\cite{Parra-Murillo2016}. Such strong peak energies would not be easily reached with conventional femtosecond sources traditionally used for SaS. \emph{Third}, the 532~nm wavelength of the excitation source is compatible with existing spontaneous Raman spectrometry setups (i.e., strong Raman signals alongside grating transmission and SPAD detection efficiencies).

After exciting the sample with the laser, the Stokes and antiStokes wavelengths are separated by a dichroic mirror. The entire antiStokes spectrum is sent, without further dispersion or frequency selection, to a SPAD detector---we refer to this as \textit{bucketing}. Conversely, the Stokes photons are sent to a programmable spectrometer~\cite{Berto2017,Sturm2019}, consisting of a digital micromirror device (DMD) which performs the frequency filtering of the dispersed light with an array of on-off switchable mirrors. The raster-scanned Stokes photons are detected by a separate SPAD detector to compile a classical Stokes spectrum. The two signals are connected to a coincidence counting device, which temporally tags the arrival time on each arm to build coincidence histograms, as seen in Fig.~\ref{fig:concept}~(b) for diamond under different repetition rates. This system allows us to simultaneously measure Stokes and SaS spectra, as seen in Fig.~\ref{fig:characterization}~(b). 

The SaS coincidence histograms of Fig.~\ref{fig:concept}~(b) are characteristic of those reported in previous SaS experiments, wherein the central peak---corresponding to a single laser pulse---is dominant over the off-zero peaks corresponding to coincidence events between different laser pulses. The sample in this figure is diamond, the prototypical sample for SaS experiments because of its isolated Raman resonance at 1332~cm$^{-1}$ with a strong cross section. Because the SaS process is mediated by the same quantum of molecular vibration---whose approximately 10~ps lifetime is much shorter than the time separation between pulses---these off-center peaks correspond to \textit{accidental coincidences}. This feature has been well documented in the literature, and the SaS coincidences in this main peak have been shown to violate Cauchy--Schwarz~\cite{Kasperczyk2015} and Bell inequality tests in the polarization basis~\cite{Sier2025}. In Fig.~\ref{fig:characterization}~(b), the measured Stokes spectrum reveals the characteristic Raman mode of diamond along with a nonzero noise floor, including a low-level bleed through of the glass substrate at around 700 $\mathrm{cm}^{-1}$. The Stokes is plotted on log scale to emphasize that the corresponding SaS spectrum, in stark contrast, has a background level of zero, for the coincidence window of 25 ps used here.

\begin{figure}[!h]
\centering
\includegraphics[width=\linewidth]{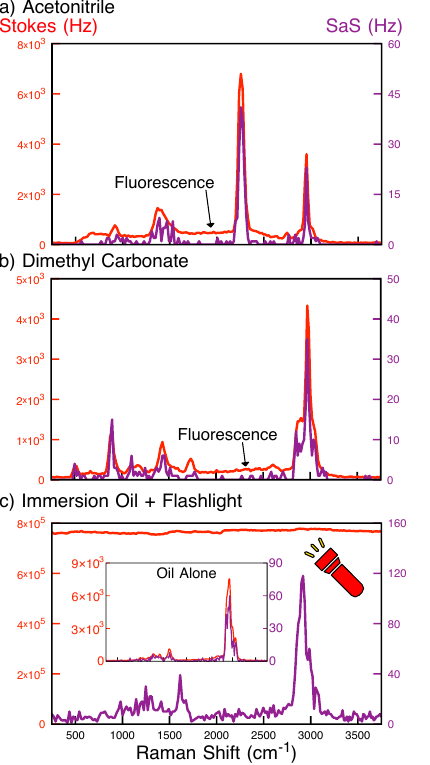}
\caption{Results of antiStokes-heralded SaS spectroscopy on three different samples labeled in subpanels (a) through (c). The acquisition time for each DMD pixel (Raman spectral shift resolution of approximately 20~$\mathrm{cm}^{-1}$) is 1 s; both $y$-axes, Stokes and SaS in Hz, were measured simultaneously in this same integration time. Laser excitation was set at 30 mW with 1 MHz repetition rate. See text for full discussion on the observed results of chemical selectivity and background resilience.}
\label{fig:results}
\end{figure}

Parasitic background reduction is a common feature of our SaS spectroscopy results. In Fig.~\ref{fig:results}~(a), the spectra are from acetonitrile, in which four main modes are dominant within our spectrometer: CH bending, CC stretching, CN stretching, and CH stretching. In this sample, the sticker chambers used to hold the liquid contaminated the acetonitrile with a non-negligible fluorescent background, as clearly seen in the Stokes spectrum. In the SaS spectrum, with a coincidence window of 25 ps, this background drops to zero (barring accidental coincidences at most 1--2~Hz). Indeed, the majority of the SaS background is 0~Hz, and the contrast is significantly enhanced. In Fig.~\ref{fig:results}~(b), similar results are shown for a sample of dimethyl carbonate, a common substance used in battery technologies, whose chemistry often comes with fluorescent parasitic signals.

Remarkably, SaS spectroscopy is resilient to ambient light. Fig.~\ref{fig:results}~(c) shows results for two different configurations of an oil specimen. For this oil sample, there is no parasitic fluorescence contribution as seen in (a) and (b). Here, the spectrometer was illuminated with a flashlight, shining incoherent white light indirectly to the Stokes spectrometer and SPAD detector, with partial splash to the antiStokes arm. While the Stokes signal shows a flat spectrum at nearly the saturation level of the SPAD detector, in the SaS spectrum, with the same 25 ps coincidence window, the Raman structure is strikingly recovered. As discussed for the simulated results of Fig.~\ref{fig:simulation}, there is a trade-off between SaS signal strength and background intensity for different coincidence window sizes; in all measurements here, 25 ps was used. In either case, the coincidence windows should be motivated by the knowledge of system IRF and Raman lifetimes.

\begin{figure}[!h]
\centering
\includegraphics[width=\linewidth]{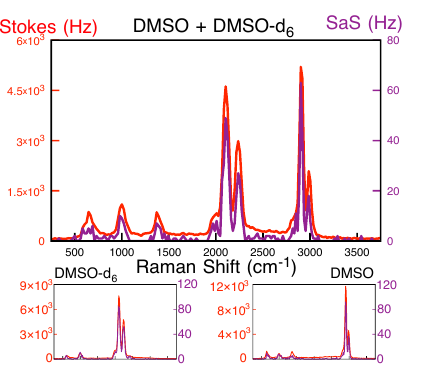}
\caption{Results of antiStokes-heralded SaS spectroscopy on a equal mixture of dimethyl sulfoxide (DMSO) and deuterated dimethyl sulfide (DMSO-$\mathrm{d}_6$). The acquisition time for each DMD pixel (Raman spectral shift resolution of approximately 20~$\mathrm{cm}^{-1}$) is 1 s; both $y$-axes, Stokes and SaS in Hz, were measured simultaneously in this same integration time. Laser excitation was set at 30 mW with 1 MHz repetition rate. See text for full discussion.}
\label{fig:mixed}
\end{figure}

Most importantly for analytical applications, heralded SaS spectroscopy allows for chemical quantitation. In Fig.~\ref{fig:mixed} we show the SaS spectra of equal parts mixture of dimethyl sulfoxide and deuterated dimethyl sulfide, respectively labeled DMSO and DMSO-$\mathrm{d}_6$ in the figure. The insets at bottom show the individual species measured separately. Because SaS is a coherent effect, one may expect that the mixed SaS spectrum would show signs of coherent superposition and interference effects. However, the results show that the heralded-SaS measurements respond with the same chemical-specific spectrum as the classical counterpart---namely, that the two species incoherently mix. These results demonstrate that SaS spectroscopy retains chemical information while providing contrast against noise, opening the door for applying SaS spectroscopy to Raman imaging and multiplexed compressive Raman imaging\cite{Wilcox2012,Soldevila2019,Sturm2019,Scotte2018}.

\section*{Conclusion}

In this paper, we have demonstrated a new spontaneous Raman spectroscopy technique enhanced by correlations of Stokes and antiStokes scattered photons sharing the same quanta of molecular vibrations. The result is a spectrum with stark signal-to-background contrast using only conventional spontaneous Raman laser excitation and detection technologies. The fast Raman process itself is what provides the \textit{start} and \textit{stop} timing clicks for this method, allowing for a paramount decoupling of time-gating from the speed of the excitation pulse. The spectral bandwidth of the pulse can be narrow, to enable high-resolution spectroscopy, and the temporal gate can be optimized independently, i.e., with faster detectors, to suppress background levels. Crucially, this improvement in contrast is accompanied by the explicit resonant mode selection provided by the quantum state measurement, enabling applications in chemical quantitation and Raman imaging. For future works, we envision extending this spectrometer to fully operate in the antiStokes path, providing a means towards two-dimensional spontaneous Raman spectrometry executed entirely on the detection end and thus vastly simplifying the complexity of traditional two-dimensional coherent spectroscopy experiments. More immediately, the methods in this work can be readily applied to Raman imaging and supervised compressive sensing of chemical species.

\textbf{Supplementary Information.} A brief Supplementary Information section is provided containing details of the full experimental schematic and its components.

\textbf{Acknowledgements.} The authors are grateful to Frank Schlawin for his feedback and guidance on the theory section. The authors thank H. Yang and Z. Ferdous for advice on the programmable spectrometer and Raman spectroscopy, J. Belheine for preliminary assistance on the apparatus, and A. Mahurkar for useful discussions on the model.

\textbf{Funding.} This work was supported by the French National Research Agency (ANR) through the QuantERA II Programme as part of the QM3 (Quantum Multi-Modal Microscopy) project (Grant No. ANR-24-QUA1-0001). The QuantERA II Programme has received funding from the European Union's Horizon 2020 research and innovation programme under Grant Agreement No. 101017733.

\textbf{Disclosures.} The authors declare no conflicts of interest.

\textbf{Data availability.} Data and simulation methods underlying all results presented are available from the authors upon reasonable request.

\bibliography{References.bib}

\pagebreak
\begin{center}
\textbf{\large Supplementary Information: \\ Correlation-Heralded Spontaneous Raman Spectroscopy}


\end{center}

\setcounter{equation}{0}
\setcounter{figure}{0}
\setcounter{table}{0}
\setcounter{page}{1}
\makeatletter
\renewcommand{\theequation}{S.\arabic{equation}}
\renewcommand{\thefigure}{S.\arabic{figure}}

\begin{figure}[!h]
\centering
\includegraphics[width=\linewidth]{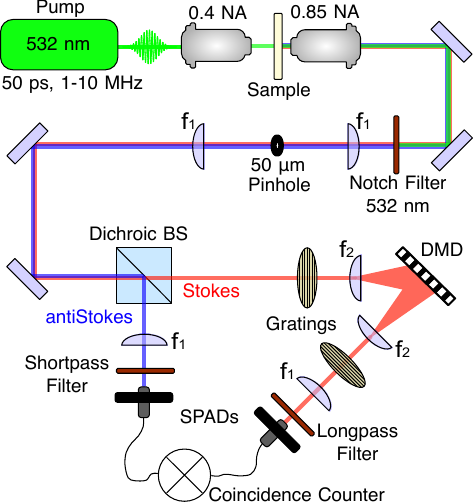}
\caption{Schematic of SaS programmable spectrometer. See body of text for full description of optical path and specification of components.}
\label{fig:schematic}
\end{figure}

The full schematic depicting the SaS spectrometer is depicted in Fig. \ref{fig:schematic}. All relevant components with models and their specifications are listed below. 

The sample is illuminated with the pulsed laser system with an excitation microscope objective and the scattered light is collected by another objective in transmission geometry. The illumination and collection around the sample is in this geometry to satisfy the momentum phase-matching conditions of the SaS process~\cite{Klyshko1977}. For future applications to microspectroscopy, this condition could pose potential challenges in designing sample holders and/or microscope apparatus which traditionally use a reflection (EP) geometry.

The light is then passed through a confocal pinhole, which is used for filtering stray background light, ensuring focus-point excitation in the sample, and for spatially mode-matching the scattered light to the SPAD detector apertures \cite{Vento2023}. A notch filter removes the Rayleigh scattered light of the excitation beam and the filtered light is then separated into Stokes and antiStokes paths by a dichroic beamsplitter. The antiStokes arm is not spectrally measured, but rather all focused into a SPAD detector after passing through a shortpass filter to further isolate the blueshifted wavelengths from any redshifted light.

The Stokes signal is sent to a programmable spectrometer. Firstly, a grating disperses the light and a lens captures the first diffracted order to focus onto the micromirror array of a DMD. The reflected light from the DMD is then collimated by an identical lens, followed by a second identical grating to minimize dispersion. The first-order diffracted light from the DMD is then focused into a separate SPAD detector, in front of which a longpass filter further isolates the redshifted signal. The two SPADs are fed to a photon counter and time-arrival tagger to measure coincidence events between the signals.

\begin{itemize}
    \item Laser: Evolase IGUL-PS-532-50, 532 nm central wavelength, 50 ps pulse width, and tunable repetition rate 50 kHz to 10 MHz.

    \item Single-photon Avalance Photo Diode (SPAD): Micro Photon Devices (MPD) Photon Detection Module (PDM) free space series, 50~$\mu$m active area and 35 ps FWHM jitter.

    \item Photon/coincidence Counter: PicoQuant HydraHarp 400, Mulichannel Picosecond Event Timer.

    \item Digital Micromirror Device (DMD): Ajile AJD-4500.

    \item Diamond sample: Thorlabs Electronic-grade Single Crystal diamond, ELSC20.

    \item Oil sample: Nikon, Immersion Oil Type F.

    \item Flashlight: Energizer Metal Compact LED.

    \item 0.4 NA Objective: Leitz Wetzlar Phaco 1 L 32.

    \item 0.85 NA Objective: Nikon CFI Plan Fluo 60X.

    \item Lens $\mathrm{f}_1 = 50$~mm: Thorlabs AC254-050-A-ML.

    \item Lens $\mathrm{f}_2 = 100$~mm: Thorlabs AC254-100-A-ML.

    \item Dichroic Beamsplitter: Chroma F48-525 T2 LPXR.

    \item Gratings: Wasatch 600 lpmm, 600 nm central wavelength.

    \item Notch Filter: Thorlabs NF533-17.

    \item Longpass Filter: Thorlabs FELH0550.

    \item Shortpass Filter: Thorlabs FESH0525
    
\end{itemize}

Lastly, the spectra presented here are displayed in units of wavenumbers ($\mathrm{cm}^{-1}$), being the Raman shifts relative to the excitation at 0 $\mathrm{cm}^{-1}$. The raw data were taken by raster scanning the DMD mirrors in groups, or pixels, of 4 mirrors, for a total of 219 pixel data points. We converted from pixels to wavenumbers by performing a polynomial fit, of third order, to the data points. For reference points in the fitting calibration, we matched the prominent peaks in the acetonitrile and DMSO samples to their documented Raman shifts in the literature. The resulting spectral resolution from this calibration is 18.5 $\mathrm{cm}^{-1}$ per DMD pixel.

\end{document}